\documentclass[
  aps,
  prl,           
  reprint,       
  superscriptaddress,   
  showpacs,      
  floatfix,      
  amsmath,amssymb,
]{revtex4-2}

\usepackage{graphicx}      
\usepackage{dcolumn}       
\usepackage{bm}            
\usepackage{amsmath}
\usepackage{amssymb}
\usepackage{xcolor}        
\usepackage{mathtools}
\usepackage{hyperref}      
\hypersetup{
  colorlinks=true,
  linkcolor=blue,
  citecolor=blue,
  urlcolor=blue
}

\begin{document}


\title[Unveiling Data Structure]{Unveiling Data Structure}

\author{Isabela Antoniacomi Martins}
\affiliation{Department of Physics,  Federal University of Paran\'a, 81531-980, Curitiba, Brazil}
\affiliation{Interdisciplinary Center for Science, Technology and Innovation CICTI, Federal University of Paran\'a, 81531-980, Curitiba, Brazil}
\author{Thiago Lima Prado}
\author{Franco Luiz Fontoura Teixeira}
\affiliation{Department of Physics,  Federal University of Paran\'a, 81531-980, Curitiba, Brazil}
\affiliation{Interdisciplinary Center for Science, Technology and Innovation CICTI, Federal University of Paran\'a, 81531-980, Curitiba, Brazil}
\author{Gabriel Vinicius Ferreira}
\affiliation{Department of Physics,  Federal University of Paran\'a, 81531-980, Curitiba, Brazil}
\affiliation{Interdisciplinary Center for Science, Technology and Innovation CICTI, Federal University of Paran\'a, 81531-980, Curitiba, Brazil}

\author{Norbert Marwan}
\affiliation{Potsdam Institute for Climate Impact Research (PIK), Member of the Leibniz Association, 14473 Potsdam, Germany}
\affiliation{Institute for Physics and Astronomy, University of Potsdam, Potsdam, 14476, Germany}
\affiliation{Institute for Geosciences, University of Potsdam, Potsdam, 14476, Germany}

\author{J\"urgen Kurths}\email{juergen.kurths@pik-potsdam.de}
\affiliation{Potsdam Institute for Climate Impact Research (PIK), Member of the Leibniz Association, 14473 Potsdam, Germany}
\affiliation{Department of Physics, Humboldt University Berlin, 12489 Berlin, Germany}
\author{Sergio Roberto Lopes}\email{lopes@fisica.ufpr.br}
\affiliation{Department of Physics,  Federal University of Paran\'a, 81531-980, Curitiba, Brazil}
\affiliation{Interdisciplinary Center for Science, Technology and Innovation CICTI, Federal University of Paran\'a, 81531-980, Curitiba, Brazil}




\date{\today}

\begin{abstract}
Data generated by physical, biological, and complex systems generally display a mixture of noncorrelated-stochastic, correlated-stochastic, or deterministic behaviors that emerge from the interaction between the generating system and its environment. The identification of these regimes has relied on classifiers built from marker values, which can only assign a given data to a regime through comparison with other systems or with surrogate data. Here we show that the symmetry properties of recurrence microstates provide a diagnostic, rather than a classification, of these three data properties. Each regime imprints a distinct fingerprint on the occurrence probabilities of microstate classes, allowing stochasticity, correlated stochasticity, and determinism to be identified directly from the structure of a single data, with no reference to or comparison with other systems.
\end{abstract}

\maketitle

Natural patterns emerge from many interacting parts and forces acting across scales \cite{Meena2023Emergent,vicsek2002,ball1999}. In some systems, a single driver dominates the dynamics, effectively suppressing other weaker contributions and yielding an essentially deterministic signature, as in the tidal response to the Moon's gravitational pull.
A similar hierarchy governs the El Ni\~no--Southern Oscillation (ENSO), whose tropical Pacific warming and cooling dominate global climate variability \cite{neelin1998}; unlike the tides, it arises from ocean--atmosphere feedback that may act as a self-sustained or stochastically excited oscillator, giving it a quasi-periodic rather than deterministic character \cite{wang2018}.

Laboratory simulations of earthquake faults offer another complementary, controlled setting in which the dominant driver can itself be tuned. Friction experiments reproduce the shear loading of natural faults \cite{veedu_2020,meleVeedu2020,gualandi2023}, with the ratio between the stiffness of the loading system and a critical rheological stiffness acting as the single parameter governing the resulting dynamics \cite{barbot2019}. For large ratios, sliding is stable, producing shear-stress data with only weak, quasi-periodic modulation of stochastic motion; as the ratio approaches the critical threshold, the same driver destabilizes the system into stick-slip cycles, alternating between slow and fast ruptures. Unlike the tides or ENSO, where the driver fixes the character of the dynamics, these experiments show that a single, continuously tunable driver can move a system between deterministic and stochastic regimes, offering a controlled analogue for the transition between slow-slip and seismic rupture in natural faults \cite{veedu_2020,meleVeedu2020,gualandi2023}.


In practice, real-world time series 
emerge as a mixing of deterministic, correlated, and uncorrelated stochastic processes, shaped by the number of interacting components, their coupling strength, and the scale of observation \cite{xu_2008, flores2024,mckay2022}. Over time, these properties of the data undergo changes. Correctly interpreting such data requires more than detecting them; it requires quantifying a fingerprint of the data's behavior attributable to each regime. Otherwise, deterministic drivers can be mistaken for noise, correlated fluctuations can be misread as random, and genuinely stochastic processes can be over-interpreted as evidence of hidden dynamics, with direct consequences for how physical, biological, and complex systems in general are modeled and understood.

The characterization of these properties has relied on the qualitative evaluation of markers, whose values, alone or combined, are interpreted against empirical or heuristic thresholds to infer the underlying behavior of the data \cite{BandtPompe2002,RossoLarrondoMartinPlastinoFuentes2007,MarwanRomanoThielKurths2007,He_2016}. Such marker-based schemes are, by construction, classifiers: they assign data to a category based on where a marker value falls relative to a reference range. Their reliability depends critically on the choice of thresholds, the quality of surrogate comparisons, and the assumption that the reference range itself is representative of the regime being tested \cite{flauzino2025}.

In this letter, we depart from this paradigm. Rather than classifying data by comparing marker values, we show that stochasticity, correlated stochasticity, and determinism are revealed directly by the mathematical symmetries of recurrence microstates (RMs). These symmetries are intrinsic to the structure of the data: their presence or breaking is not a matter of degree to be judged against a threshold, but a fingerprint that unequivocally determines the nature of the underlying process. What we introduce is not merely a classifier of data properties, but a diagnostic tool. A classifier maps a marker value onto a category through external comparison; a diagnostician identifies the condition of the system from features that are necessary and sufficient consequences of that condition. Accordingly, the emergence or breaking of a given symmetry of RMs automatically determines the properties of the data, requiring no marker comparison, surrogate data, or arbitrarily thresholds.

Our technique consists of the following steps: Let $\mathcal{D} = (\vec{x}_i)_{i=1}^{K}$ be a sequential representation of a vector data. From $\mathcal{D}$, we extract small sequences $\mathbf{X}_{(q)}$ of length $N$: $\mathbf{X}_{(q)}=(\vec{x}_i)_{i=q+1}^{q+N},\, N\ll K$. The recurrence condition between two sequences embedded  in $\mathcal{D}$ is given by
\begin{equation}\label{eq:recurrence_expression}
r_{(i,j)}=\Theta(\varepsilon-\|\vec{x}_i-\vec{x}_j\|),
\end{equation}
where $\Theta(\cdot)$ is the Heaviside step function, $\varepsilon$ is a threshold distance. The binary variable $r_{(i,j)}$ equals unity whenever both states are closer than $\varepsilon$, and zero otherwise, indicating whether the system has recurred to a previously visited region of the suitable phase space.

 Applying Eq. \ref{eq:recurrence_expression} to two sequences results in square matrices $\mathbf{M}\equiv\mathbf{R}(\mathbf{X}_{(n)},\mathbf{X}_{(m)})$, where
\begin{equation}\label{eq:recurrence_microstate}
            \mathbf{R}(\mathbf{X}_{(n)},\mathbf{X}_{(m)})\coloneqq\begin{bmatrix}
                r_{n+1,~m+1} & \dots & r_{n+1,~m+N} \\
                \vdots & \ddots & \vdots \\
                r_{n+N,~m+1} & \dots & r_{n+N,~m+N}
            \end{bmatrix}.
        \end{equation}
This matrix defines a RM of size $N$~\cite{Corso2018Entropy,prado2020}, and it consists of a small part of the recurrence plot defined as $\mathbf{R}(\mathcal{D},\mathcal{D})$~\cite{eckmann1987}. The probability of a given RM is estimated by its relative frequency of occurrence over all $N \times N$ sub-matrices extracted from the recurrence plot: $p(\mathbf{M}_j)=\Omega(\mathbf{M}_j)/(\Sigma_{i=1}^{N^{*}} \Omega(\mathbf{M}_i))$, where $\Omega(\mathbf{M}_j)$ is the number of times $\mathbf{M}_j$ occurs and $N^*=2^{N^2}$ is the number of distinct RMs.

It is known that RMs appear in classes of equiprobable microstates  \cite{flauzino2025}. To express a general form of such classes, let $\mathcal{T}$ be the transposition operator and $\mathcal{L}_\sigma$ be the operator which swaps rows following a permutation $\sigma\in \Gamma$, where $\Gamma$ is a general permutation group. Then, a RM class $G_a$ is defined by the set of RMs that satisfy
\begin{equation}\label{eq:microstate_class_general}
            G_a(\mathbf{M}, \Gamma)=\bigcup_{\sigma_{i},\sigma_{j}\in \Gamma}\{\mathcal{L}_{\sigma_j}\mathcal{T}\mathcal{L}_{\sigma_i}\mathbf{M},\ ~\mathcal{T}\mathcal{L}_{\sigma_j}\mathcal{T}\mathcal{L}_{\sigma_i}\mathbf{M}\}.
\end{equation}

For an uncorrelated stochastic process, the data set satisfies the disorder condition, and $\mathcal{D} = (\vec{x}_i)_{i=1}^{K}$ is composed of independent values. Hence, $ (\vec{x}_i) \overset{d}{=} (\vec{x}_{\sigma(i)}), \,\forall \, \sigma \in S_N$ and  the probability distribution of the set is invariant under an arbitrary $\sigma \in S_N$, where $S_N$ is the symmetric group \cite{sagan2001}
\begin{equation}
    S_N = \{ \sigma: \{1,...,N\} \to \{1,...,N\} \mid \sigma_i \neq \sigma_j, \forall \, i \neq j \}.
\end{equation}
It follows immediately from Eq. \ref{eq:microstate_class_general} that for $\Gamma = S_N$, RMs remain equiprobable under an arbitrary row/column swap and transpose operation \cite{flauzino2025}, reflecting the underlying uncorrelated dynamics.

%


Let us now analyze what occurs to the probabilities as we move beyond uncorrelated stochasticity. As temporal correlation is introduced into the data, the probabilities are observed to undergo a degeneracy breaking. In this way, the fingerprint of full degeneracy obtained for uncorrelated stochasticity gives rise to new classes that are non-degenerate with respect to one another while remaining internally degenerate. We can formalize this new scenario by defining $T_N$ as a restricted symmetry group containing only the relevant $\sigma$ permutations that preserve time correlation between sequence elements, which translates to preserving adjacent rows/columns in the RMs
\begin{equation}\label{eq:T_N_group}
        T_N = \{ \sigma \in S_N \,|\, \sigma_i=i \, \  \text{or} \,  \ \sigma_i = N + 1 - i \, ,  \forall \, i \}.
    \end{equation}
The restriction implies either identity or order reversal of the set elements $(\vec{x}_i)$, thereby ensuring that any two adjacent elements remain adjacent under permutations.  By applying $\Gamma = T_N$ to Eq. \ref{eq:microstate_class_general}, we obtain a richer structure of probability sub-classes that observably reflect the adequate degeneracy-breaking class patterns under correlated stochasticity.

For deterministic systems, these sub-classes undergo a degeneracy breaking once again, producing an even richer structure of sub-sub-classes composed solely of a particular RM and its transpose partner. Thus, we can restrict the symmetry group further to include only the identity symmetry
\begin{equation}\label{eq:I_N_group}
        I_N = \{ \sigma \in S_N \,|\, \sigma_i=i, \forall \, i \}.
    \end{equation}

In this way, the data structure mathematically imposes a complete set of degenerate probability classes depending on the characteristics of the data. The structure of RM equiprobability classes thus obeys
\begin{equation}\label{eq:microstate_class}
        G_a(\mathbf{M}, \Gamma), \quad
        \Gamma = S_N, T_N, I_N.
\end{equation}
where $\Gamma$ is identified with the adequate RM probability symmetry group for each data regime: (\textit{i}) $S_N$ for stochastic,(\textit{ii}) $T_N$ for time-correlated stochastic and, (\textit{iii}) $I_N$ for deterministic data. The index $a$ is defined as a finite multi-index whose length records the level of symmetry refinement, relative to the underlying symmetry group. Given the nested structure $I_N \subseteq T_N \subseteq S_N$, for $ \Gamma = S_N: \rightarrow a~=~(i);  
    \Gamma = T_N: \rightarrow a = (i, j); 
    \Gamma = I_N: \rightarrow a = (i, j, k)$.
        
Therefore, considering RM of size $N=3$, the data structure mathematically imposes a complete set of 26 degenerate probability classes $G_i$ for uncorrelated noise, 102 degenerate probability sub-classes $G_{i,j}$ for correlated noise, and finally 288 degenerate probability sub-sub-classes $G_{i,j,k}$ for deterministic data  (vide supplemental material (SM)).
\begin{figure}[htb]
    \centering
    \includegraphics[width=1.0\linewidth]{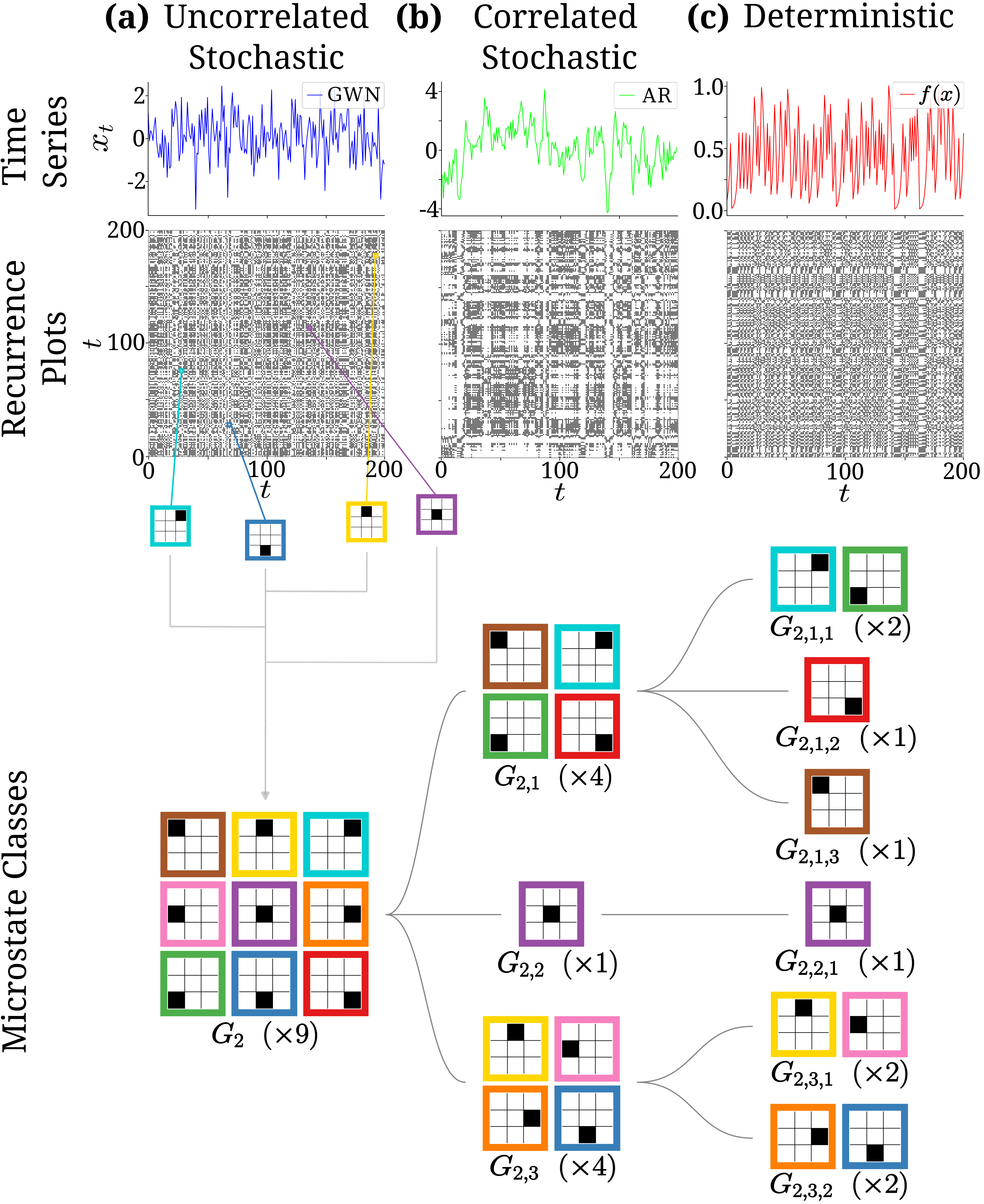}
    \caption{\textit{Structural degeneracy of data based on recurrence microstates analysis}. In the column (a) we consider a Gaussian white noise (GWN) data, column (b) an autoregressive model (AR) data and column (c) a generalized Bernoulli chaotic map ($x_{i+1}=f(x_i)=\beta x_i \bmod1, \beta = 1.89$) data with their respective recurrence plot matrices with the vicinity threshold $\varepsilon$ computed with the \texttt{RecurrenceMicrostatesAnalysis.jl} package \cite{ferreira2025} using the condition of maximum RM entropy \cite{prado2020,jaynes1957,jaynes1957b}. All 9 RMs of the $G_2$ class exhibit the same occurrence probability and are therefore said to be degenerate for GWN. This set of 9 RMs is then regrouped into three new sub-classes, internally degenerate but distinct from one another, characterizing data that remain stochastic but now exhibit temporal correlation (e.g., AR). Again, each of these three new sub-classes undergoes a further degeneracy breaking, decomposing into 6 new sub-sub-classes, again internally degenerate but not degenerate with respect to one another, characterizing a deterministic system.}
    \label{fig:figure1}
\end{figure}

A representation of this degeneracy breaking is shown in Fig. \ref{fig:figure1}, considering only the RM class with a single recurrence (the $G_2$ class and its sub- and sub-sub-classes depicted in colored filled squares). In the SM, we show that this degeneracy breaking is a fact for all other RM classes as well. For uncorrelated stochastic data depicted in column (a) of Fig. \ref{fig:figure1}, all $9$ $G_2$ class one-recurrence microstates occur with equal probability, as already established in the literature \cite{flauzino2025}. When temporal correlation is introduced, this degeneracy is broken into 3 sub-classes $G_{2,j}$, in which the occurrence probabilities are equal among their members but vary between sub-classes. This degeneracy breaking occurs whenever temporal correlation is introduced, regardless of the specific data under consideration; i.e., the signature of correlated stochastic data reemerges within each of the three sub-classes in the form of the internal degeneracy of each sub-class. The emergence of these sub-classes stems from RMs row permutations that do not preserve the temporal ordering of the sequence (Eq. \ref{eq:T_N_group}). For instance, exchanging row 1 with row 2 causes the temporal order of the sequence to be neither preserved nor reversed. Such an exchange is permitted for uncorrelated data, but it is forbidden for stochastic data with temporal correlation. As a result, the degeneracy is broken into sub-classes, as depicted in column (b) of Fig. \ref{fig:figure1}. Finally, when matrix transposition is considered, a second degeneracy occurs. Stochastic and time correlated stochastic data are invariant to any transposition, including RMs that remain unchanged upon this operation. However, for deterministic data, these transposition-invariant RMs define another sub-sub-class (Eq. \ref{eq:I_N_group}) and a new breaking of the degeneracy of RM classes $G_{2,j,k}$ emerges, as may be observed in column (c) of Fig. \ref{fig:figure1}. 

\begin{figure}[htbp]
    \centering
    \includegraphics[width=1.0\linewidth]{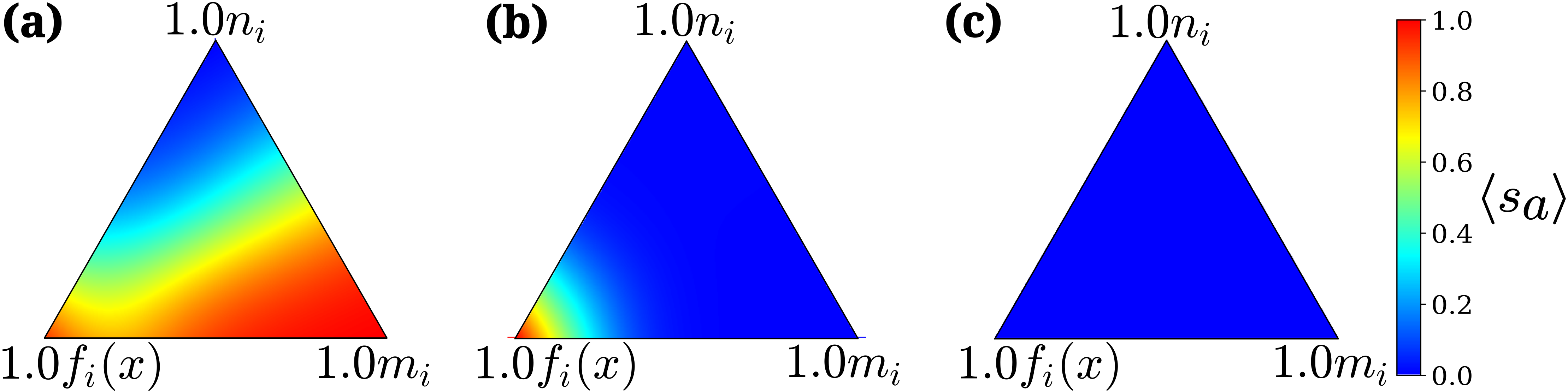}
    \caption{\textit{Simplex of the mean standard deviation of the ensemble mean probabilities (within each class) across: (a) $26$ $N=3$ RM classes $G_i$, (b) $102$ RM sub-classes $G_{i,j}$, and (c) $288$ RM sub-sub-classes $G_{i,j,k}$}. The RMs probabilities mean value consider $S=2000$ samples of $W=2000$ data points each. The simplex depicts in the vertices a pure deterministic ${x_{i+1}=f_i(x_i)}=\beta x_i$ with $\beta=1.89$ system, an autoregressive process (AR) and a Gaussian white noise (GWN). Higher values of $\left\langle s_a \right\rangle$ show significant differences between RMs mean probabilities within the $G_a$ classes while low $\left\langle s_a \right\rangle$ indicates small or nonexistent differences, confirming the mathematical condition for  probabilities degeneracies of all classes $G_a$ as may be observed in the deep blue areas. The complete deep blue in Panel (c) is the cabal proof of the mathematical condition of degeneracy off all classes $G_{i,j,k}$.}
    \label{fig:figure2}
\end{figure}

To demonstrate that all $G_a$ classes of RMs shown in Fig. \ref{fig:figure1} behave in a fully synchronous manner, Fig. \ref{fig:figure2} provides a simplex plot of the mean standard deviation $\left\langle s_a \right\rangle$ of the ensemble mean probabilities standard deviation within each class $G_a$ across the 26 classes $G_i$ (panel (a)), 102 sub-classes $G_{i,j}$ (panel (b)), and 288 sub-sub-classes $G_{i,j,k}$ (panel (c)), computed over 2000 time series data sets of length 2000. A low value of $\left\langle s_a \right\rangle$ represents equal probabilities for the RMs in the same class $G_a$. The three vertices of each simplex correspond to pure GWN, AR, and deterministic data, while the remaining pixels represent linear mixtures of the three data types, generated point-by-point following
\begin{equation}\label{eq:simplex}
    z_i = \alpha n_i + \gamma m_i + \nu f_i(x),
\end{equation}
that consists of a mixed time series, where $n_i$, $m_i$, and $f_i(x)$ denote GWN, AR, and deterministic data, respectively, and $\alpha$, $\gamma$, $\nu$ are mixture weights satisfying $\alpha + \gamma + \nu = 1$ and $0 \leq \alpha, \gamma, \nu \leq 1$.
%
%
%

In Fig. \ref{fig:figure2} the coefficients of Eq. \ref{eq:simplex} vary the contribution of each system to the mixture $z_i$ in steps of 0.05. Recurrence microstate analysis was performed with the \texttt{RecurrenceMicrostatesAnalysis.jl} package \cite{ferreira2025}. Fig. \ref{fig:figure2}(a) shows the mean standard deviation of the ensemble mean occurrence probabilities for the RMs within each of the $G_i$ classes. The vanishing mean standard deviation at the GWN vertex (deep blue tones) confirms that all 26 $G_i$ classes exhibit the same full degeneracy illustrated in Fig. \ref{fig:figure1} (column (a), for class $G_2$). Similarly, Fig. \ref{fig:figure2}(b) shows the mean standard deviation of the ensemble mean occurrence probabilities for the RMs within each of the 102 $G_{i,j}$ sub-classes. The  deep blue tones again confirm the behavior shown in Fig. \ref{fig:figure1} (column (b)), where the degeneracy of the $G_{i,j}$ sub-class was illustrated. The uniformly deep blue simplex in Fig. \ref{fig:figure2}(c) confirms the mathematical condition for the probability degeneracy of the 288 $G_{i,j,k}$ sub-sub-classes RMs that characterize deterministic data.




The autoregressive modelo (AR) of order $p=1$ is defined as
\begin{equation}
    m_{i}=\phi_{1}m_{i-1}+\chi_{i},
\end{equation}
where $\phi_{1}$ is randomly drawn from $(-1,1)$ to ensure stationarity, while $\chi_i$ is GWN. The deterministic term $f_i(x)$ is the $i$-th value of the generalized Bernoulli shift ${x_{i+1}=f_i(x_i)}=\beta x_i$ with $\beta=1.89$. A map that displays a chaotic regime  with Lyapunov exponent $\lambda=\ln\beta\approx0.637$.
\begin{figure}[htbp]
    \centering
\includegraphics[width=1.0\linewidth]{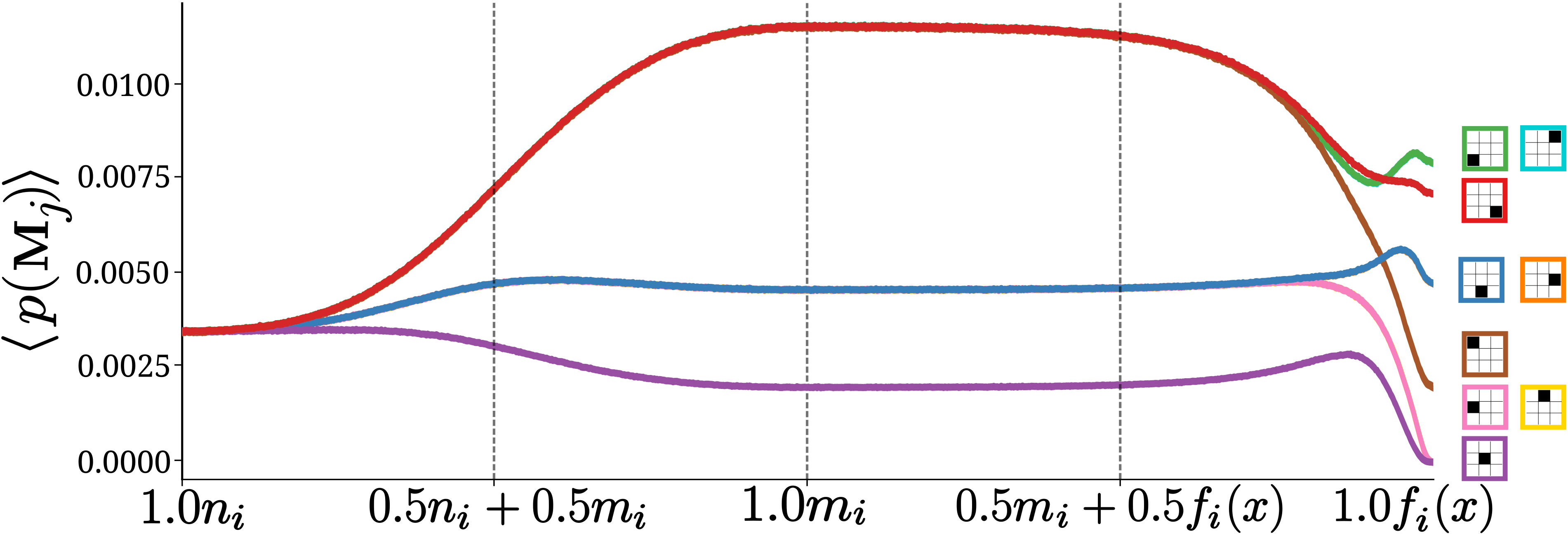}
    \caption{\textit{Structural data transition from Gaussian White Noise (GWN) to autoregressive process (AR) and finally to the deterministic data (${x_{i+1}=f_i(x_i)}=\beta x_i$ with $\beta=1.89$)}. The nine probabilities of the $G_{2}$ RM class are obtained calculating the mean RM probabilities of $B=2000$ samples with each time series size of $W=2000$. They were calculated using Eq. \ref{eq:simplex} varying continuously the contribution of each data in steps of 0.01. Initially the complete degeneracy of probabilities, the fingerprint of non-correlated stochastic data unfold into three degenerate states, now the signature of correlated stochasticity. A second transition is observed as a new break of degenerate states, unfolding the three degenerate states into final six probabilities states, finally the fingerprint of deterministic systems.}
    \label{fig:figure3}
\end{figure}

To clearly illustrate the structure of the data revealed by the properties of RM classes (Eq. \ref{eq:microstate_class_general}), Fig. \ref{fig:figure3} presents the analysis of the mean probabilities of the $G_2$ class, applied to datasets that undergo a continuous variation of their statistical properties. The process follows Eq. \ref{eq:simplex} starting purely with GWN data ($\alpha=1.0)$, which is gradually mixed with AR data up to $\gamma=1.0$. Subsequently, a deterministic signal is progressively added, again reaching a full contribution at $\nu=1.0$. The corresponding results for other $G_i$ classes are available in the SM. As the data properties evolve from GWN to AR and finally to a deterministic regime, a progressive breaking of degeneracy emerges (see Fig. \ref{fig:figure1}). This breaking constitutes what we define as a fingerprint of the underlying data properties.

Fig. \ref{fig:figure3} shows a case in which synthetic data undergo gradual changes in their properties. We now examine the performance of the data structure in real data, exemplified by public results of friction experiments \cite{veedu_2020,meleVeedu2020,gualandi2023} that simulate natural earthquake fault conditions and investigate the transition under which the same fault region may rupture in slow‐slip events (movements that occur gradually over days without generating strong seismic waves) or in sequences exhibiting slow and fast ruptures (seismic ruptures and ordinary earthquakes) \cite{veedu2016,barbot2019}. Studying this transition 
provides insight into how faults evolve near a critical stability threshold \cite{meleVeedu2020} and improves seismic hazard assessment, since regions capable of both slow and fast slip may evolve into damaging earthquakes.

Assuming that $k$ is the stiffness of the loading system and $k_c$ the critical rheological stiffness, the ratio $k/k_c$ determines whether the system is stable or unstable. If $k > k_c$, the system is sufficiently stiff and sliding is stable, so shear-stress variations are expected to exhibit only quasi-periodic modulated stochastic fluctuations. If $k < k_c$, the system becomes unstable and exhibits stick-slip dynamics (i.e., cyclic loading-and-failure behavior). Moreover, $k_c$ is not a fixed material constant: during a single experiment, it evolves with quantities that change as the fault gouge slides and deforms, acting as a bifurcation parameter of the system across the stability boundary.



\begin{figure}[htbp]
    \centering
    \includegraphics[width=1.0\linewidth]{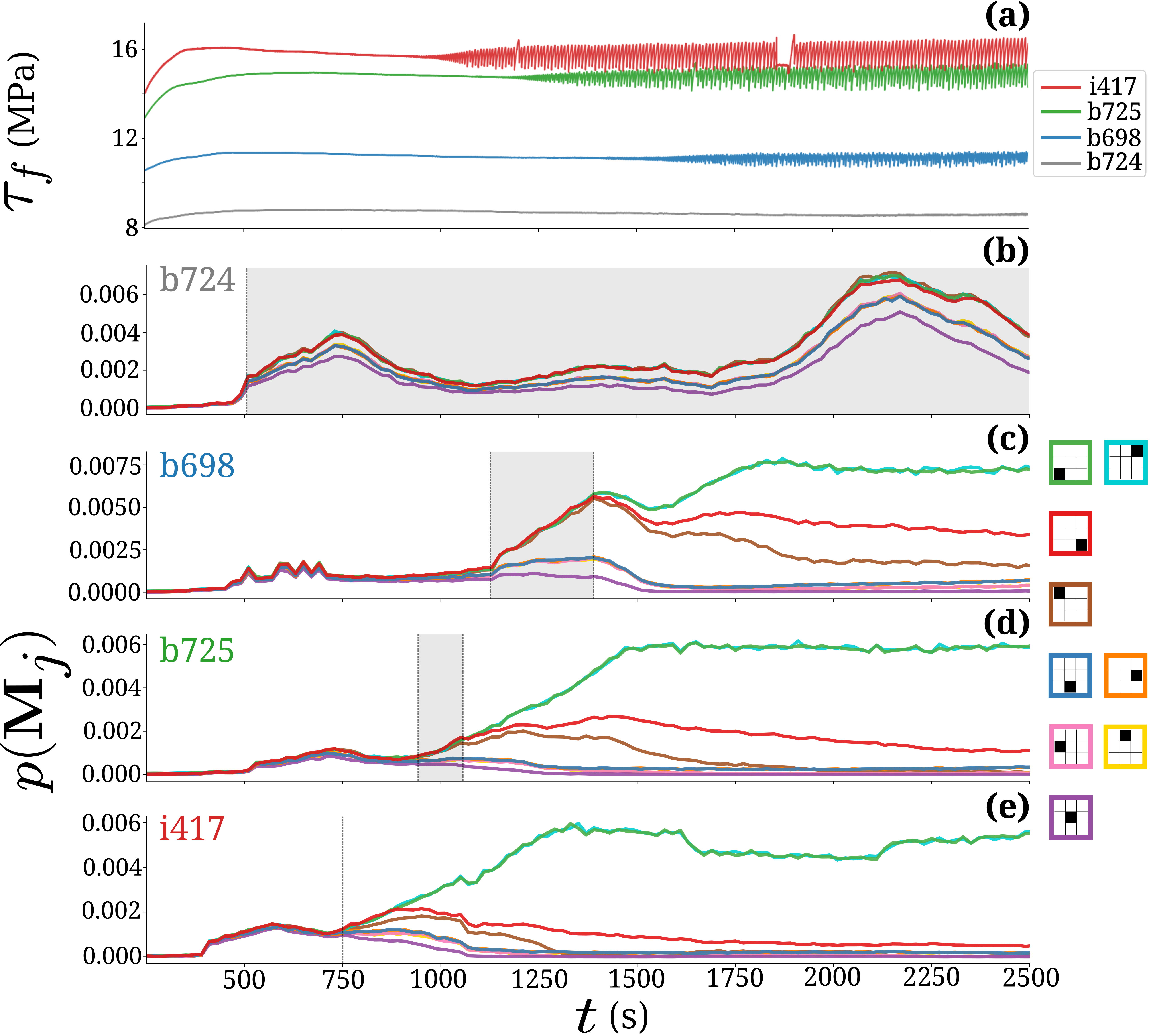}
    \caption{\textit{Structural data transition through labquakes experiments \cite{meleVeedu2020,gualandi2023,veedu_2020}.} Panel (a) shows the Frictional Shear Stress $\tau_{t}(t)$ time series. Pre-loading data ($\tau_{t}(t)=0$) were excluded.  Panels (b)-(e) show $G_2$ RM class probabilities computed from four independent realizations of the experiment. The original data was uniformly sampled at $\Delta t=0.1$ s and analyzed with a sliding window of size  $W=5000$ (500 s) and step size of 200 (20 s) samples. Each point on the x-axis correspond to the temporal center of its respective sliding window. Within these windows, the threshold $\varepsilon$ was optimized for the RM entropy maximization \cite{prado2020} and microstates probabilities were estimated as their relative frequency of occurrence. Note that all the scenarios described in \cite{veedu_2020} are observed. These include, for example, the absence of dynamical changes (bifurcations), as reported for experiment b724 (panel b); scenarios in which the dynamical properties of the system evolve over time (panels c and d); and, finally, the strong deterministic influence of the high normal pressure, which governs the system's behavior (panel e). }
    \label{fig:figure4}
\end{figure}
Corroborating this stable-unstable transition, our analyzes clearly reveal changes in the statistical properties of the data, which evolve from stochastic fluctuations without temporal correlation to correlated stochastic dynamics and ultimately to data exhibiting strong deterministic features.
In this scenario, capturing the precise properties of the frictional data fluctuations can lead to an enhanced ability to predict future behavior.

Fig. \ref{fig:figure4} panel (a) depicts the results of the frictional shear stress, $\tau_t$, during friction experiments \cite{meleVeedu2020,gualandi2023,veedu_2020}. Panels (b)-(e) plot the structure of the $G_2$ class RMs through its probabilities, computed via sliding windows over the $\tau_t$ time series of four independent experiment realizations b724, b698, b725 and i417; other classes show similar results and are presented in SM. The properties of the data change during the experiment: for the first part of it, all probabilities of $G_2$ class RMs are degenerate, and  the data are characterized by small amplitude time-uncorrelated stochasticity, i.e. fluctuations strongly associated with equilibrium states. The changes in degeneracy anticipate the onset of a transition in the properties of the data, which starts developing time correlated stochastic data as the $G_{2,j}$ classes appearance denounce depicted in light gray-shaded areas in panels (b)-(d).

At the limit of low normal stresses, panel (b) -- the b724 case, the regime of stochasticity with memory persists until the end of the experiment, with no observable changes in the signal dynamics, as previously observed in the original experiment \cite{meleVeedu2020}. In the intermediate regime, panels (c) and (d) (b698 and b725 cases) exhibit a progressive reduction in the duration of the stochastic regime with memory as function of the normal load pressure, followed by a transition to a signal with deterministic properties since as time evolves, the $G_{2,j}$ classes suffer a breaking of the degeneracy, identified by the emergence of $G_{2,j,k}$ classes. In this scenario, the signal exhibits dynamic properties that evolve over time reported as bifurcations in the description provided in the original paper \cite{meleVeedu2020}. Finally, in the high normal stress regime in panel (e) (i417 case), the signal switches directly from a memoryless stochastic regime to a deterministic regime, again without any observable dynamic changes. This last scenario reveals the presence of strong deterministic drivers, clearly the large normal stress and the dynamic properties of the gouge in the experiment. Our analysis suggests that after the maximum action of this driver, bifurcations in the system may be altering the characteristics of the data, which evolve into deterministic data superimposed by temporally correlated stochastic noise, identified by the RMs probability curves beginning to degenerate once again. However, this last effect was not reported in the original article \cite{meleVeedu2020}.

Thus, the analysis of the data structure uncovers the scenario already presented by the data \cite{meleVeedu2020,gualandi2023} and, more importantly, anticipates future events, as can be observed in the moments when degeneracy breaking begins, which precedes the corresponding shift in the time series dynamics. In fact, observing the tendency of the probabilities to become less non-degenerated in Fig. \ref{fig:figure4} panels (b)-(e) already acts as a precursor to future states only revealed in later times by the experiment.

In conclusion, we have shown that stochastic, temporally correlated stochastic, and deterministic signals imprint a distinct and reproducible signature (a fingerprint) onto the occurrence probabilities of RMs. For uncorrelated stochastic data, all RMs within a given class occur with identical probability, resulting in complete degeneracy. Temporal correlation lifts part of this degeneracy, reorganizing the microstates into internally degenerate but mutually distinct sub-classes, while deterministic dynamics break it further, splitting these sub-classes into finer sets of internally degenerate but individually distinguishable sub-sub-classes. This hierarchical structure constitutes a fingerprint that is intrinsic to the statistical structure of the data itself, rather than emerging only through comparison with other data. Our results establish a criterion for diagnosing the underlying nature of data, whether stochastic, correlated stochastic, or deterministic, from the RM probability distribution alone, without reference datasets, surrogate testing, or prior knowledge of the data. This self-referential character makes the method particularly well suited to empirical time series analysis for which no ground truth or comparison signal is available, broadening the applicability of RM-based analysis to a wide range of experimental and observational settings. 

We also show that the same characteristics are observed in laboratory experiments modeling the behavior of geological faults and the possible evolution of earthquakes, demonstrating the method's applicability to experimental data. Furthermore, details of the data properties associated with this transition observed in the experiment may provide predictions of future states.
\begin{acknowledgments}
Conselho Nacional de Desenvolvimento Cient\'ifico e Tecnol\'ogico (CNPq), Grants Nos. 300281/2026-9 (SRL), 407072/2022-5 (SRL), 443575/2024-0 (SRL), 305189/2022-0 (TLP), 408254/2022-0 (TLP), 318849/2025-9 (TLP),
144558/2025-4 (FLFT) and 158101/2025-1 (IAM); the INCT-NeuroComp (CNPq Grant No. 408389/2024-9); Coordena\c c\~ao de Aperfei\c coamento de Pessoal de N\'ivel Superior (CAPES), Grants Nos. 88881.895032/2023-01 (SRL) and 88881.189166/2025-01 (TLP); Coordena\c c\~ao de Aperfei\c coamento de Pessoal de N\'ivel Superior -- Brasil (CAPES) -- Finance Code 001 (GVF).
\end{acknowledgments}

Data availability --- The data that support the findings of this Letter are openly available \cite{veedu_2020}; embargo periods may apply.

The authors used AI-Claude Sonnet 5.5, September/October 2026 to improve the grammar and readability of this manuscript.

\bibliographystyle{apsrev4-2}
\bibliography{referencias}   

\end{document}